\documentclass{aastex631}

\usepackage[section]{placeins}

\begin{document}

\title{Survival of Small Carbonaceous Dust Created by WR 140} 
\author[0000-0002-4660-7452]{Emma P. Lieb}
\affiliation{University of Denver, Denver, CO}

\author[0000-0003-0778-0321]{Ryan M. Lau}
\affiliation{IPAC, Pascadena, CA}

\author[0000-0003-1495-2275]{Jennifer L. Hoffman}
\affiliation{University of Denver, Denver, CO}

\author[0000-0002-8234-6747]{Takashi Onaka}
\affiliation{Department of Astronomy, Graduate School of Science, University of Tokyo, Tokyo, Japan}

\author[0000-0002-8092-980X]{Peredur M. Williams}
\affiliation{Institute for Astronomy, University of Edinburgh,
Royal Observatory, Edinburgh, Scotland}

\author[0000-0002-2106-0403]{Yinuo Han}
\affiliation{Division of Geological and Planetary Sciences, California Institute of Technology, 1200 E. California Blvd., Pasadena, CA 91125, USA}

\author[0000-0003-4402-6475]{Kotomi Taniguchi}
\affiliation{National Astronomical Observatory of Japan, National Institutes of Natural Sciences, 2-21-1, Osawa, Mitaka, Tokyo 181-8588, Japan}
\affiliation{Astronomical Science Program, The Graduate University for Advanced Studies, SOKENDAI, 2-21-1 Osawa, Mitaka, Tokyo 181-8588, Japan}

\author[0000-0002-2090-9751]{Andreas A.C. Sander}
\affiliation{Zentrum für Astronomie der Universität Heidelberg, Astronomisches Rechen-Institut, Mönchhofstr. 12-14, 69120 Heidelberg, Germany}
\affiliation{Interdisziplin{\"a}res Zentrum f{\"u}r Wissenschaftliches Rechnen, Universit{\"a}t Heidelberg, Im Neuenheimer Feld 225, 69120 Heidelberg, Germany\label{inst:iwr}}

\author{Kenji Hamaguchi}
\affiliation{NASA Goddard Space Flight Center, Greenbelt, MD}
\affiliation{University of Maryland Baltimore County, Catonsville, MD}

\author{Gerd Weigelt}
\affiliation{Max Planck Institute for Radio Astronomy, Bonn, Germany}

\author{Sergey V. Marchenko}
\affiliation{ADNET Systems, INC., Bethesda, MD}

\author{Matthew J. Hankins}
\affiliation{Arkansas Tech University, Russellville, AR}

\author[0000-0002-2806-9339]{Noel D. Richardson}
\affiliation{Department of Physics and Astronomy, Embry-Riddle Aeronautical University, 3700 Willow Creek Rd, Prescott, AZ 86301, USA}

\author[0000-0003-4520-1044]{G.~C.\ Sloan}
\affiliation{Space Telescope Science Institute, 3700 San Martin Drive, Baltimore, MD 21218, USA}
\affiliation{Department of Physics and Astronomy, University of North Carolina, Chapel Hill, NC 27599-3255, USA}

\author{Anthony F.J. Moffat}
\affiliation{Département de physique, Université de Montréal, 1375 avenue Thérèse-Lavoie-Roux, Montréal, QC, H2V 0B3, Canada}

\author{Hideo Matsuhara }
\affiliation{Institute of Space \& Astronautical Science, Kanagawa, Japan}

\author{Michael F. Corcoran}
\affiliation{Catholic University of America, Washington DC}
\affiliation{NASA Goddard Space Flight Center, Greenbelt, MD}

\author{Theodore R. Gull}
\affiliation{NASA Goddard Space Flight Center, Greenbelt, MD}

\author{Olivia C. Jones}
\affiliation{United Kingdon Astronomy Technology Centre, Edinburgh, Scotland}

\author{Thomas I. Madura}
\affiliation{San Jose State University, San Jose, CA}

\author[0000-0003-4801-0489]{Macarena Garcia Marin}
\affiliation{European Space Agency, Space Telescope Science Institute, Baltimore, MD}

\author{Florentin Millour}
\affiliation{Observatoire de la Cote d'Azur, Nice, France}

\author{Mark R. Morris}
\affiliation{University of California - Los Angeles, Los Angeles, CA}

\author{Patrick W. Morris}
\affiliation{California Institute of Technology, Pasadena, CA}

\author[0000-0002-9213-0763]{Christopher M. P. Russell}
\affiliation{Department of Physics and Astronomy, Bartol Research Institute, University of Delaware, Newark, DE}

\author{Joel Sanchez-Bermudez}
\affiliation{Instituto de Astronom\'ia, Universidad Nacional Aut\'onoma de M\'exico, Ciudad de M\'exico, Mexico}

\author{Anthony Soulain}
\affiliation{University of Sydney, Sydney, Australia}

\author{Peter Tuthill}
\affiliation{University of Sydney, Sydney, Australia}

\begin{abstract}
Carbon-rich Wolf-Rayet binaries with O-type companions are key producers of carbonaceous dust. The Wolf-Rayet binary WR 140 is a principal example of such a system; it produces dust from colliding winds periodically every 7.93 yr. Using JWST MIRI images, {we studied the dust color temperature of circumstellar dust around WR 140 and measured a shallow radial temperature profile $\propto r^{-0.15}$ inconsistent with dust in radiative equilibrium with the stellar radiation field, $\propto r^{-0.4}$}. This suggests the presence of nano-sized, stochastically heated grains in the circumstellar shells. {We also used the numerical dust emission modeling tool DustEm to analyze } the spectral energy distributions of all the dust shells detected by MIRI around WR 140 and to quantify the dust masses of both the nanodust ($a\leq0.001~\mu$m) and small grain ($a\leq0.1~\mu$m) populations. We identify a dust survival rate of 30$\%$ out to at least 50,000 au from the central binary and infer that most of the dust processing concludes within the first 10,000 au. These results demonstrate that WR 140 is producing nanodust that survives its intense stellar environment. 

\end{abstract}

\section{Introduction}
Dust emission makes up a significant fraction of the Milky Way's radiative output and therefore contributes to the overall energy balance of the Galactic disk. This energy balance is crucial for regulating star formation
and driving galaxy evolution \citep{Kim2015,Galliano2018,Krumolz2018}. There are a variety of Galactic dust sources that produce an array of interstellar dust types; the most prominent stellar sources are Asymptotic Giant Branch (AGB) stars and supernovae, but dust may also form in-situ in the interstellar medium  \citep[ISM;][]{Jones2005,Anderson2007,Sarangi2018}. However, an often overlooked dust source is massive, carbon-rich Wolf-Rayet stars in binary systems with O-type companions. A binary of this type, denoted ``WCd," forms dust when its wind velocities, mass-loss rates, and orbital geometry allow for sufficient wind-wind collisions. 
{In this wind collision region, the densities of the stellar winds are enhanced. The higher metal abundances and more efficient cooling of the enhanced WR wind provide the sufficient conditions for dust condensation.}
{Significant theoretical and modeling work has been done to explain the colliding wind dust production mechanism \citep{Usov1991,Hendrix2016,Eatson2022}. Specifically, \cite{Usov1991} showed that dust formation in colliding winds is enabled by significant radiative cooling of the shocked WC wind.} This dust formation process creates grains in a range of sizes, as well as molecules that produce the spectral signatures associated with polycyclic aromatic hydrocarbons (PAHs; \citealt{Marchenko2017,Lau2020, Taniguchi2025,  Wu2026}). 

While the dominant stellar source of carbon dust in the local Universe is thought to be carbon-rich AGB stars, the timescales needed for these stars to evolve to the AGB phase ($\sim 10^{9}$ yr; \citealt{Iben1983}) are too long for them to be a major dust source in the early Universe (Galliano et al. 2008). The need for rapid dust production is exacerbated by the presence of carbonaceous dust grains identified in the first Gyr of cosmic time\citep{Witstok2023}. This makes WCd binaries an attractive candidate for the source of this dust, as they can evolve to a WC dust production phase in under $10^6$ yr and can remain in dust production for at least $10^5$ yr \citep{Iben1965,Crowther2023}. {Dust formation by WCd binaries can be efficient, exhibiting dust production rates up to $\sim10^{-6}$ M$_\odot$ yr$^{-1}$ \citep{Lau2020}.} 
WCd binaries are also being revealed in lower-metallicity environments of other galaxies, which suggest they may form in similar metallicity environments earlier in cosmic time (\citealt{Lau2021}, Rose et al. 2026). Therefore, by exploring the dust produced by WCd binaries in our Galaxy, we will be better equipped to study those at low metallicities \citep{Lau2021}. 
\begin{figure}
    \centering
    \includegraphics[width=\linewidth]{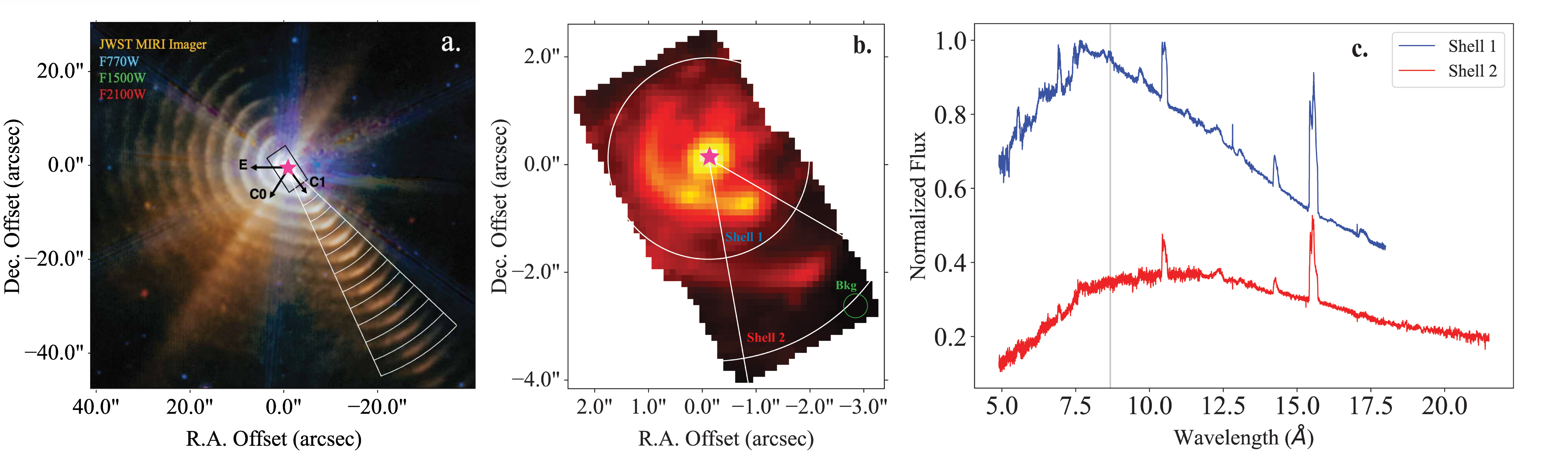}
    \caption{{Setting the Scene.} a: False-color RGB image of WR 140, using the MIRI F770W, F1500W, and F2100W filters with the three major directions C1, C0, and E indicated with black arrows. Adapted from \cite{Lau2022}. b: MIRI+MRS field of view in Channel 2 in the Medium subchannel at 8.67 $\mu$m, with custom apertures (overlaid in white) consisting of annular segments with outer radii of 2.86\arcsec~and 5.88\arcsec~for Shells 1 and 2, respectively. c: MRS spectra of Shells 1 and 2, extracted from the apertures shown in panel b. The gray line indicates 8.67 $\mu$m, which corresponds to the wavelength slice shown in panel b.}
    \label{fig:orientingfig}
\end{figure}
The dust production in WCd binaries was discovered through ground-based IR photometry \citep{Cohen1975}, but JWST has opened up an entirely new chapter in the study of these unique systems. 
\par Of the $\sim$115 known Galactic WR binaries, $\sim$80 are WCds \citep{Crowther2023}. We now know of at least six WCd systems whose dust survives for hundreds of years \citep{Lau2022, Han2025, Richardson2025, White2025}. 
WR 140 is a hallmark example of a dust-producing WR binary (WC7pd+O5.5fc; $P=7.93$ yr; $e=0.8993\pm0.0013$; \citealt{Thomas2021}). Its history of dust production has been well studied by photometry and resolved, ground-based imaging for several decades \citep{Monnier2002,Williams2009}. Later, a larger spatial extent of its dust structure was realized when JWST Mid-Infrared Instrument (MIRI) imaging revealed 17 nested shells surrounding the central binary  (Fig.~\ref{fig:orientingfig}; \citealt{Lau2022}). WR 140 forms these dust shells once every orbit when the wind-collision conditions are favorable during the stars' periastron passage. \cite{Lieb2025} analyzed images from a second JWST visit to confirm that the dust structures persist, and calculated that each shell moves away from the stars with a speed of about 2600 km s$^{-1}$. {While WR 140 itself may not be a substantial dust producer compared to other sources of dust production, its well-defined orbit and predictable timing of dust formation around periastron passage allows for a detailed study of this process.} The extreme environments around WR stars create hostile conditions for dust grain survival, which is important to characterize in order to understand their contribution to the dust in the ISM. In this work, we investigate the evolution of the grain properties at large distances from WR 140 to assess the dust survivability and further our understanding of the dependence of ISM dust enrichment on WCd binaries. 
\par
This paper is structured as follows. Section \ref{obs} describes the data we used in this work. Section \ref{results} explains the methods we used to calculate the dust color temperatures, the detailed SED modeling we performed, and the results from each analysis. Section \ref{discussion} provides the interpretations of our results. Section \ref{conclusion} summarizes our findings. 

\section{Observations}\label{obs}
The data used in this work were taken with JWST MIRI \citep{Wright2015}. The two sets of images were obtained on 2022 July 27 (orbital phase $=$ 0.71, roughly 5.5 yr after the last periastron passage) during the Director's Discretionary Early Release Science program (ID $=$ ERS 1349, hereafter referred to as Cycle 1) and on 2023 September 8 (orbital phase $=$ 0.85, 6.7 yr after the last periastron passage) during Cycle 2  (ID $=$ 3823; \citealt{Lau2022}). The filters used for both sets of images were F770W, F1500W, and F2100W, which correspond to wavelengths of 7.7, 15, and 21 $\mu$m, respectively. Additionally, during the Cycle 1 observations, a set of Medium Resolution Spectrometer (MRS; \citealt{Wells2015}) observations were also obtained in all four channels (Ch 1$-$4) and all three grating settings (SHORT, MEDIUM, LONG), resulting in spatially resolved spectra from 4.9$-$28.1 $\mu$m with a spectral resolving power of R $\approx$ 1500$-$3500 \citep{Lau2022,Taniguchi2025}. Our data is available under MAST \dataset[DOI: 10.17909/3mkq-ck18]{https://doi.org/10.17909/3mkq-ck18}.
\par We performed PSF and background subtractions of the images that repeated the methods of \citet{Lieb2025}. To extract the dust spectra from the MIRI+MRS data and the 3-band SEDs from the MIRI+Imager data, we created custom apertures shaped like annular segments with outer radii corresponding to the midpoints between shells (Fig.~\ref{fig:orientingfig}, white overlay in panels a \& b). The azimuthal extent of each custom aperture was $\sim30^{\circ}$. To extract the background flux for subtraction in the MRS data, we used a circular aperture with a radius of 0.55\arcsec~at an off-shell position.
We stitched together the MRS spectra extracted from the 12 sub-bands from all four MRS channels additively from the median flux density of each overlapping wavelength range. From each on-shell position, we subtracted an off-shell position to remove background noise (see \citealt{Taniguchi2025} for a detailed description of the MRS field of view). Finally, the MRS spectra were normalized to the Channel 1 LONG sub-band, which covers the continuum between 6.3 and 7.7 $\mu$m. 
To account for the background in the 3-band Imager photometry, we subtracted the aperture sum of the off-dust annular segments that span the northwest section of the images. 

We focused our analysis on three directions away from the central binary. These directions are denoted ``C1," which points toward the southwest and hosts the most shells, ``C0," which points towards the southeast and contains an overdensity of dust where the shells are less distinct than elsewhere, and ``E," which is directly to the east of the central stars. Figure \ref{fig:orientingfig}a illustrates these directions from the central binary; see also \cite{Williams2009} and \cite{Lieb2025} for more detailed descriptions of these regions. We calculated radial distances using an assumed distance to WR 140 of 1.64 kpc \citep{GaiaDR3}. It should be noted that for the E direction, all radial distances have been deprojected to account for the 3D geometry of the dust along our line of sight \citep{Lieb2025}. The radial distances in the C1 and C0 directions have not been deprojected, as almost all of the dust is in the plane of the sky in the C1 and C0 directions.
\section{Results and Analysis } \label{results}
\subsection{Dust Color Temperature}\label{dustcolor}
\begin{figure}
    \centering
    \includegraphics[width=\linewidth]{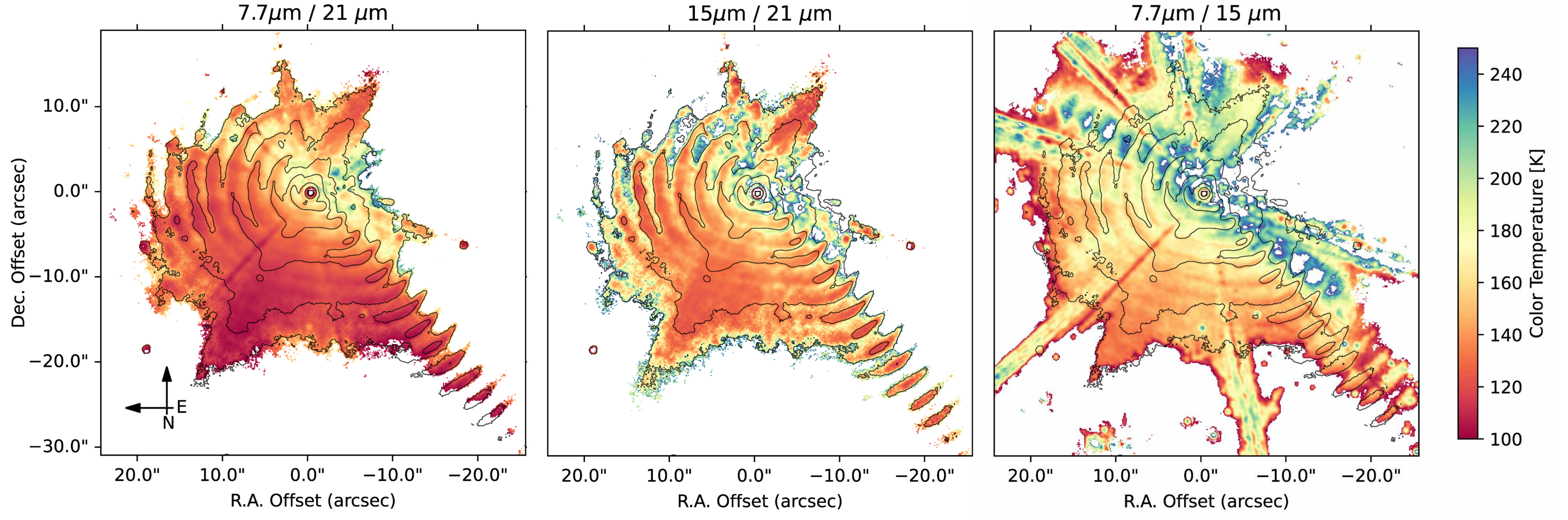}
    \caption{{Dust Color Temperature Maps.} Color temperatures of the dust in WR 140, calculated for each pixel element of the Cycle 2 MIRI images from the ratio of the modified Planck function at 7.7 $\mu$m/21 $\mu$m (left), 15 $\mu$m/21 $\mu$m (center), and 7.7 $\mu$m/15 $\mu$m (right). Figure~\ref{fig:cy1maps} in Appendix \ref{appendixA} shows the equivalent maps for the Cycle 1 data.}
    \label{fig:tempmaps_cycle2}
\end{figure}

The intensity of the observed dust emission, $F_{\lambda}$, can be approximated by a modified Planck function
if the emission is optically thin. When $\lambda$ is sufficiently long compared to the dust grain size ($\lambda \gg a$), the dust optical depth $\tau_\mathrm{d}$ can be approximated as a power law as a function of wavelength: $\tau_\mathrm{d} \propto \lambda^{-\beta}$, where $\beta$ represents the dust emissivity index. In this work we assume $\beta = 1.2$, the approximate value for amorphous carbon grains \citep{Williams2009}. Employing both these approximations, we calculate the dust color temperature $T_\mathrm{d}$ by taking the ratio of the modified Planck function at two wavelengths, $\lambda_1$ and $\lambda_2$: 
\begin{equation}
\frac{F_{\lambda_1}}{F_{\lambda_2}} = \left( \frac{\lambda_1}{\lambda_2} \right) ^{-\beta}\frac{B_{\lambda_1}(T_\mathrm{d})}{B_{\lambda_2}(T_\mathrm{d})}
\label{eqn:1}
\end{equation}
By calculating this dust color temperature for every pixel in our images in two of our filters, we created dust-temperature maps of the extended dust emission surrounding WR 140 (Figure \ref{fig:tempmaps_cycle2}). Prior to this calculation, we deconvolve the shorter-wavelength images from their respective PSFs using the Scikit-image \textit{restoration.richardson\_lucy} function \citep{scikit-image}.
Then, using the \textit{convolve} function from Astropy \citep{astropy}, we convolve the shorter wavelength image with the PSF of the corresponding longer-wavelength image so that each image has the same spatial resolution. The PSF models we used in the convolutions were created using \textit{STPSF} (formerly \textit{WebbPSF}; \citealt{Perrin2012}). This resolution matching of our images ensures a high accuracy in our final dust color temperatures.

{We note that Equation 1 assumes a single optically thin dust component, but the purpose of this analysis is to investigate spatial trends in the dust temperature properties. A more detailed dust SED analysis is conducted in Section \ref{modeling} with DustEM.}

\subsubsection{Dust Color Temperature Variations}\label{variations}

\begin{figure}[h!]
    \centering
    \includegraphics[width=\linewidth]{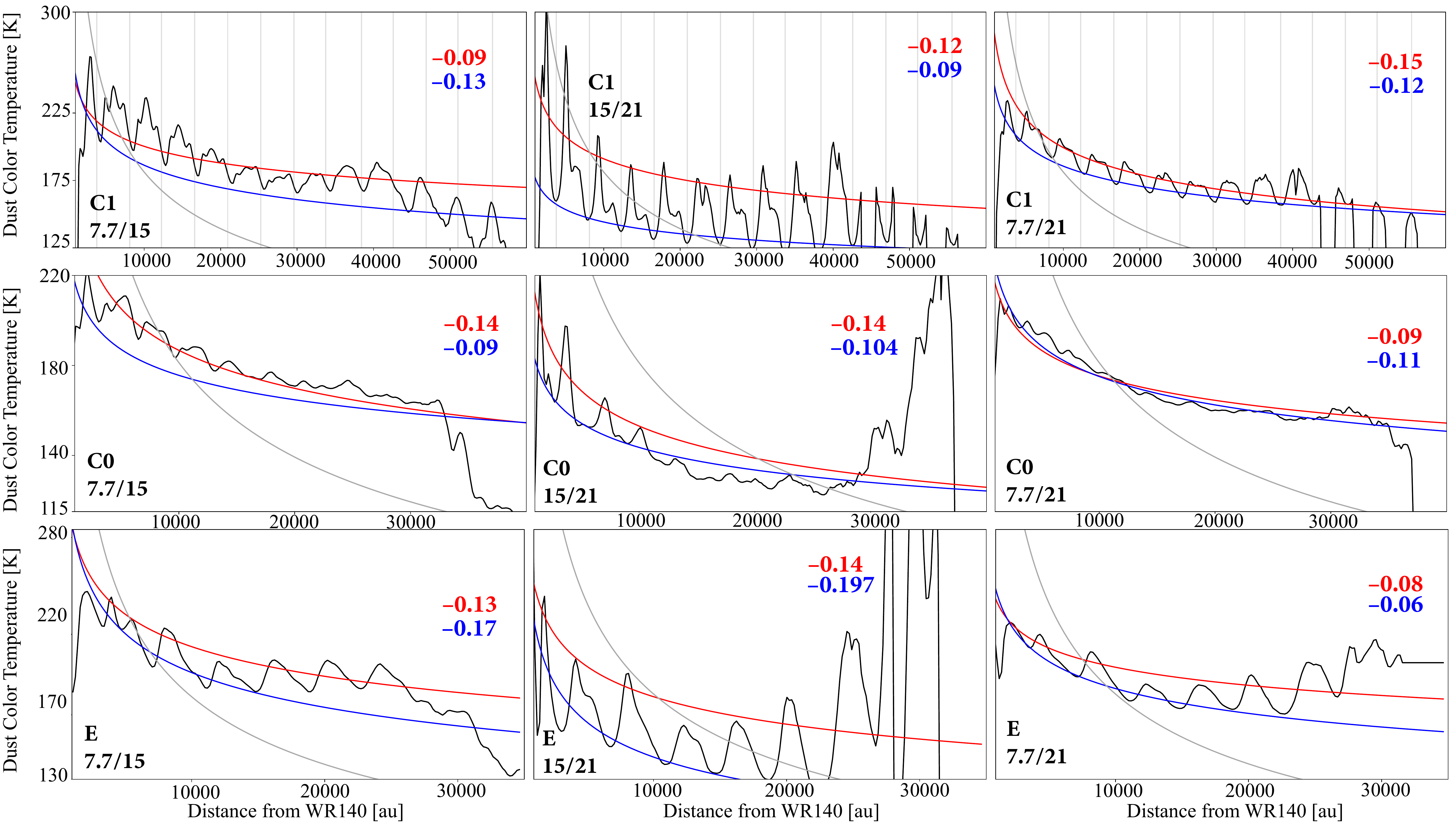}
    \caption{{Radial Dust Color Temperature Profiles.} Median of 30 radial dust color temperature profiles (black lines) for Cycle 2 at 7.7~$\mu$m/15~$\mu$m (\textit{left}), 15~$\mu$m/21~$\mu$m (\textit{center}), and 7.7~$\mu$m/21~$\mu$m (\textit{right}) through the major dust structures defined in Figure \ref{fig:orientingfig}: C1 (top), C0 (\textit{middle}), and E (\textit{bottom}). Red and blue solid curves represent power-law fits to the temperature of the shells (minima) and inter-shells (maxima), respectively. The red and blue labels indicate the power-law indices for the red and blue curves, respectively. Gray curves illustrate a power-law index of $-0.38$, which is the expected falloff for dust in thermal equilibrium with the radiation field. Gray vertical lines in C1 (top) panels indicate the flux profile maxima which occur with a median separation of 2.67\arcsec~(4380 au at our assumed distance of 1.64 kpc; \citealt{Lau2022}). Figure~\ref{fig:cy1colortemps} in Appendix \ref{appendixA} is the equivalent figure for the Cycle 1 data.}
    \label{fig:colortempprofiles_cycle1}
\end{figure}
\par We analyzed the dependence of the dust color temperatures on radial distance from the central binary by computing temperature profiles in three radial directions (C1, C0, and E) from the binary system. These dust color temperature profiles are shown in Figure \ref{fig:colortempprofiles_cycle1}. To increase signal-to-noise and avoid noise effects from varying brightness of the persistent substructures \citep{Lieb2025}, we took the median across 30 radial profiles, each 3 pixels wide, that begin at the central binary and fan out over $\sim30^{\circ}$~covering each of the three directions (C1, C0, and E). These temperature profiles show that the temperature of the dust created by WR 140 has a global maximum of over 200 K within 5000 au from the central binary and falls to a global minimum of about 160 K outside of 40,000 au. Next, we note that the dust shells are discernible from the fluctuating shape of these curves; the local minima of the profiles correspond to the location of the bulk of the dust emission in each shell and the local maxima correspond to the inter-shell regions. This is shown in the top row of Figure \ref{fig:colortempprofiles_cycle1}, where the flux peak positions (vertical gray lines) lie in the minima of the temperature profiles. We discuss this behavior further in \S~\ref{substructure} and \ref{discussion}. Because the dust color temperature curves exhibit maxima and minima that correspond to distinct dust components around WR 140, we fitted the temperatures of these regions with separate power laws (see Table 1 for a summary of the power-law indices; fits overplotted in Figure \ref{fig:colortempprofiles_cycle1}). 

\begin{deluxetable}{ccccc}\label{relationships}
\tablecaption{Dust Color Temperature Power-Law Indices and Averages}
\tablenum{1}
\tablehead{\colhead{} & \colhead{} & \multicolumn{2}{c}{Power-Law Index} & \colhead{Average $T_{\mathrm{d}}$} \\ 
\hline
 \colhead{Direction}& \colhead{$\lambda_1(\mu \mathrm{m})$ / $\lambda_2(\mu \mathrm{m})$} & \colhead{Shell} & \colhead{Intershell} & \colhead{(K)} } 
\startdata
C1 &7.7/15 & $-0.092\pm0.019$ & $-0.134\pm0.011$ & 174\\
''&7.7/21 & $-0.152\pm0.015$ & $-0.121\pm0.002$ & 182\\
''&15/21 & $-0.119\pm0.032$ & $-0.089\pm0.006$ & 128\\
\hline
C0 &7.7/15   & $-0.137\pm0.014$ & $-0.092\pm0.011$ & 160\\
''&7.7/21   & $-0.092\pm0.005$  & $-0.108\pm0.003$ & 175\\
''&15/21   & $-0.144\pm0.014$  & $-0.105\pm0.009$ & 114\\
\hline
E&7.7/15   & $-0.131\pm0.016$ & $-0.168\pm0.021$ & 192\\   
''&7.7/21   & $-0.082\pm0.008$ & $-0.062\pm0.005$ & 192\\  
''&15/21   & $-0.139\pm0.021$ & $-0.197\pm0.017$ & 162\\
\enddata
\tablecomments{Summary of power-law relationships and average color temperatures with distance from WR 140 of the dust color temperature profiles for each temperature map ($T_d$) and each direction through the circumstellar material.}
\end{deluxetable}

The dust color temperature of all three directions decreases with radius with a power law index of $\sim-0.15$, much shallower than what is expected for dust in radiative equilibrium ($r^{-0.38}$; \citealt{Williams2009}) in both the shell and inter-shell regions. \cite{Draine2001} showed that nano-size dust grains ($a\le0.001~\mu$m) can be stochastically heated, unlike larger grains ($a\le0.1~\mu$m), due to smaller absorption cross sections and lower heat capacities. Beyond 10,000 au from WR 140, the smallest grains ($a\leq0.001~\mu$m) receive less than one UV photon per second, with each photon absorption resulting in a transient temperature spike that far exceeds that of the larger grains in radiative equilibrium; these grains rapidly cool off in $\sim 10^{-5}$ s \citep{Draine2011}.  
\begin{figure}[h!]
    \centering
    \includegraphics[width=\linewidth]{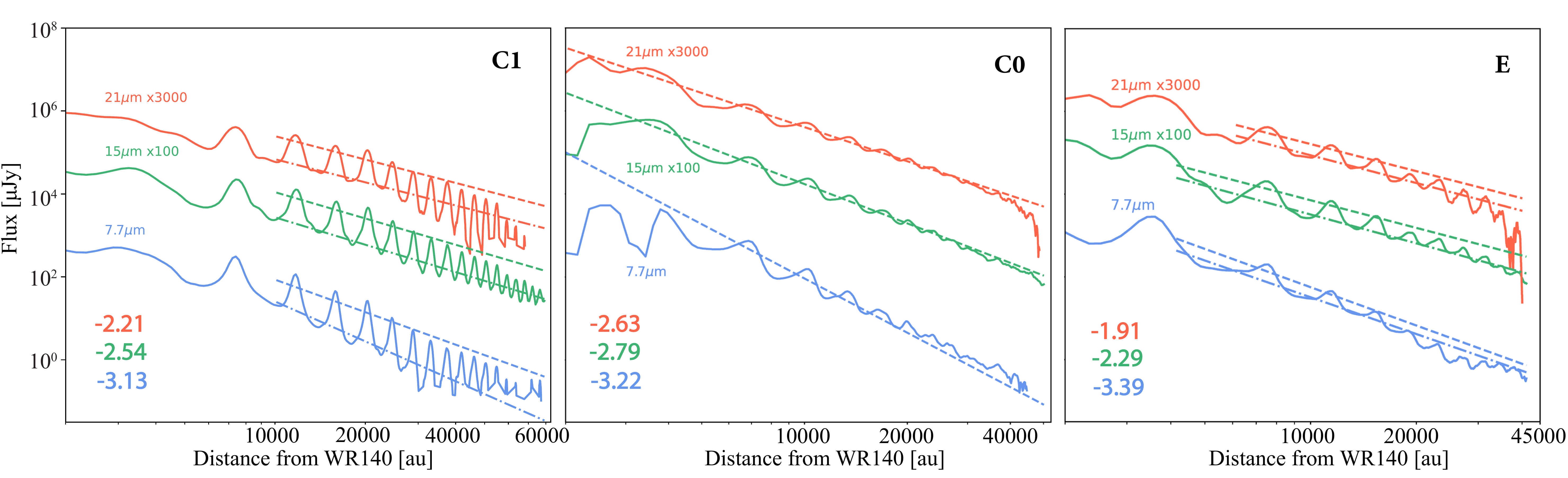}
    \caption{{Radial Flux Profiles.} Median of 30 radial flux profiles for Cycle 2 through C1 (\textit{left}), C0 (\textit{center}), and E (\textit{right}) at the three imaged wavelengths, 7.7 $\mu$m (\textit{blue}), 15 $\mu$m (\textit{green}), and 21 $\mu$m (\textit{red}). The red, green, and blue labels indicate the power-law indices for the red, green, and blue fits, respectively. The 15 $\mu$m and 21 $\mu$m profiles have been multiplied by arbitrary scale factors of 100 and 3000, respectively, for clear visualization. Dashed and dash-dotted lines represent power-law fits to the shells (flux maxima) and inter-shells (flux minima), respectively. Figure~\ref{fig:cy1flux} in Appendix \ref{appendixA} is the equivalent figure for the Cycle 1 data.}
    \label{fig:C1fluxprof}
\end{figure}
\par As shown in Figure~\ref{fig:colortempprofiles_cycle1}, the three directions through the circumstellar material we investigated (C1, C0, and E; Fig.~\ref{fig:orientingfig}) exhibit very similar dust color temperature profiles as a function of distance. However, their flux profiles tell a different story. We repeated the line profile analysis from the dust color temperature maps on the direct images to obtain the flux at each wavelength over distance from the central binary. We find that the flux falls off with distance at different rates for different wavelengths and circumstellar directions (Fig.~\ref{fig:C1fluxprof}). {As explored by \cite{Han2022}, the dust formation process is modified throughout the periastron passage of WR 140, resulting in azimuthal variation in dust formation, which suggest different dust properties. We hypothesize that the difference in the flux profiles in each direction through the circumstellar material is likely due to a difference in grain size distribution across the three regions. Our SED modelling also supports a difference in grain size abundance for each region, Figure \ref{fig:massratios} (right panel) shows that the dust mass ratio of the very small grains to the larger grains is higher in the E direction and lower in the C0 direction.}

The average dust color temperatures for all three directions and temperature maps are listed in Table 1. All three directions at all three wavelength ratios show a similar decreasing dust color temperature relationship with distance with an average power-law index of $-0.15$. 

\subsubsection{Substructure}
\label{substructure}
\par
\begin{figure}[h!]
    \centering
    \includegraphics[width=\linewidth]{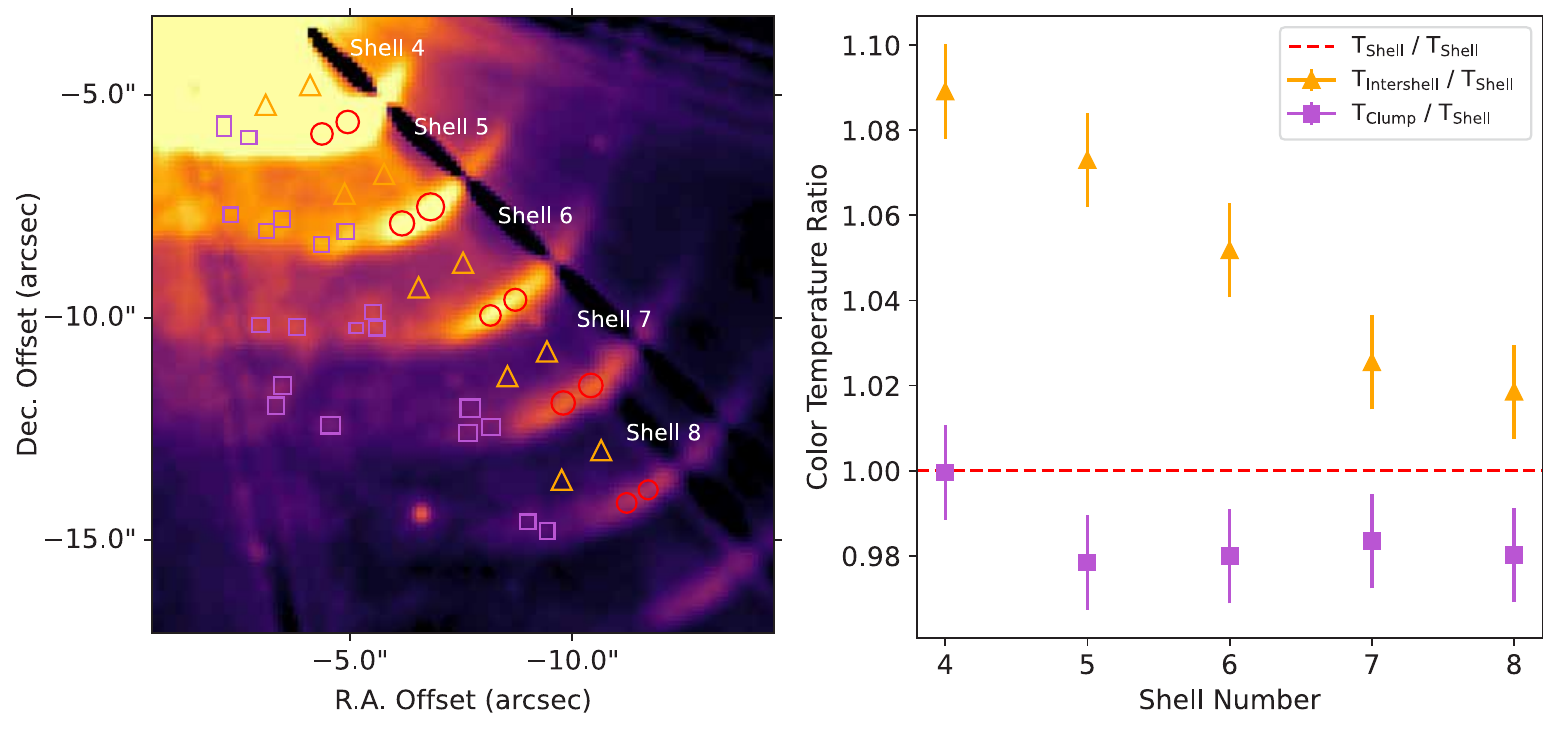}
    \caption{{Substructure Dust Color Temperature Differences.} Left: Positions of the apertures used to calculate the dust color temperature ratios (\S~\ref{substructure}) in the shells (\textit{red circles}), clumps (\textit{purple squares}), and inter-shells (\textit{orange triangles}) . Right: Dust color temperature ratios of the clumps (\textit{purple squares}) and inter-shell regions (\textit{orange triangles}) to the shells measured on the 7.7 $\mu$m/15 $\mu$m map in the C1 direction. }
    \label{fig:clumps_colortemps}
\end{figure}

 We extracted measurements from the color temperature maps in several regions in the C1 direction to further compare the dust color temperatures of different physical features of the dust structure. \cite{Lieb2025} showed that there are persistent substructures in many of the shells toward C1 (see Fig. 3 of that work), which we define by eye and denote as ``clumps". The two-epoch imaging of the expanding dust shells provided the means to
clearly distinguish the clumps from the background stars and instrument-related features. The number of these clumps varies from shell to shell; we focused this photometry on shells 4 through 8 because they contain the most visible clumpy substructures. For each shell, we placed apertures on all the clumps, 
as well as two apertures in the shell and two apertures on the inter-shell positions immediately interior to it. The radius of each aperture was 6.4 pixels, equivalent to the FWHM of the 21 $\mu$m PSF, which has the lowest resolution of our three images. Finally, we calculated the average of the dust color temperature within the aperture for each type of feature. For example, shell 5 included four clumps, so we averaged the dust color temperature in the four clump apertures to compare with the dust color temperature average of the two inner shell apertures in shell 5 and the dust color temperature average of the two apertures in the inter-shell region between shells 4 and 5 (Fig.~\ref{fig:clumps_colortemps}, left).
The right panel of Figure \ref{fig:clumps_colortemps}  displays these dust color temperature averages across shells. This analysis verifies that the dust color temperature peaks in the inter-shell regions, and also reveals that the inter-shell regions are hotter than the bulk of the shells. We hypothesize that this is because there are more nano-sized dust grains than larger grains inbetween the shells (see \S~\ref{discussion} for our interpretations of this result). Furthermore, we do not see a significant difference in temperature between the clumps and the nearby inner shells, indicating that the clumps and their shells are composed of the same populations of dust grain sizes. 

\subsection{Dust SED Fitting }\label{modeling}

\begin{deluxetable}{cc}
\tablecaption{DustEM Input Parameters}
\tablenum{2}
\tablehead{\colhead{Property} & \colhead{Value} } 
\startdata
$\rho_\mathrm{b}$ & 1.6 g cm$^{-3}$ \\
Size Distribution & log-normal \\
$a_{\mathrm{min}}-a_{\mathrm{max}}$ & $9\times10^{-4}-1.0~\mu$m   \\
$\sigma_{vsg}$ & 0.1 \\
$\sigma_{sg}$ & 1\\
$L_{*,\mathrm{WR}}$ & $9.3\times10^5 ~L_{\odot}$ \\
$T_{2/3,\mathrm{WR}}$ & 57000 K \\
$R_{2/3,\mathrm{WR}}$ & $9.79~ R_{\odot}$ \\
$L_{*,\mathrm{O}}$ & $5.0\times10^5 ~L_{\odot}$ \\
$T_{2/3,\mathrm{O}}$ & 36000 K \\
$R_{2/3,\mathrm{O}}$ & $18.2~ R_{\odot}$ \\
$d_{\mathrm{WR~140}}$ & 1.64 kpc \\
\enddata
\tablecomments{$\rho_\mathrm{b}$ is the grain material density. $a_{\mathrm{min}}$ and $a_{\mathrm{max}}$ are the minimum and maximum sizes for the two grain populations. $\sigma_{vsg}$ and $\sigma_{sg}$ are the widths of the distributions for the very small grain and small grain populations, respectively. $L_{*,\mathrm{WR}}$ and $L_{*,\mathrm{O}}$ are the luminosities of the WR and O stars, respectively. $T_{2/3,\mathrm{WR}}$ and $R_{2/3,\mathrm{WR}}$ are the temperature and radius of the WR star at $\tau=2/3$; $T_{2/3,\mathrm{O}}$ and $R_{2/3,\mathrm{O}}$ are the same parameters for the O star. $d_{\mathrm{WR~140}}$ is the Gaia DR3-derived distance to WR 140 \citep{GaiaDR3}.}
\end{deluxetable}

A significant portion of the shells around WR 140 are composed of very small grains (VSGs, $\sim0.001~\mu$m), which are transiently heated by the radiation field of the binary system \citep{Lau2023}. In order to interpret the dust color temperature maps to discern the emission from the different grain size populations, as well as examine the evolution of the dust masses as a function of distance, we require a model that can accommodate a population of transiently heated grains. We performed SED fitting to the JWST+MIRI data set using the modeling code DustEM \citep{Compiegne2011}. DustEM is a numerical model that computes the emission from dust heated by an external radiation field while incorporating grain physics \citep{Compiegne2011} and deriving the grain temperature distribution with the formalism of \citet{Desert1986}.
\par We input several parameters into DustEM to model the dust surrounding WR 140: the radiation field of the central binary, the distance of each dust component from the central binary, the grain type, the number of grain sizes, the dust-to-gas mass ratio, the specific mass density of the grain material, and the minimum and maximum grain sizes. The parameters that we fitted were the centroid of the grain size distribution ($a_0$) for two grain populations: very small grain and small grain. We chose a log-normal size distribution and fixed the minimum ($a_{min}$) and maximum ($a_{max}$) grain sizes at $9\times10^{-4}$ and 1 $\mu$m, respectively. We selected the widths of the distributions to be $\sigma_{vsg} = 0.1$ and $\sigma_{sg} = 1$ for the very small grains and small grains, respectively. We chose the minimum grain size limit such that the maximum temperature of the grain did not surpass the sublimation temperature of $\approx1800$ K when exposed to the radiation field of WR 140. 
\par We approximated the atmospheres of the central stars using synthetic spectra computed with the Potsdam Wolf-Rayet code \citep[PoWR;][]{Sander2012,Hainich2019,Grafener2002}. The effective temperatures at an optical depth of $\tau = 2/3$ are $T_{2/3,WR} = 57,000$ K and $T_{2/3,O} = 36,000$ K, and the luminosities are $L_{*,WR} = 1 \times 10^6~L_{\odot}$ and $L_{*,O} = 5 \times 10^5~L_{\odot}$. For modeling the SED, given the findings of \cite{Lau2022} and \cite{Taniguchi2025} that WR 140's circumstellar dust is full of C-rich aromatic compounds, we adopted dust grain properties that are consistent with the amorphous hydrocarbons described by \cite{Jones2013}. These grains are aromatic-rich, H-poor amorphous carbon with a bulk density of $\rho_b = 1.6$ g cm$^{-3}$. To calculate the radial distance for each dust component from the central binary, we used the Gaia-derived distance to WR 140 of 1.64 kpc \citep{Rate2020,Crowther2023}. 
Table 2 summarizes these input parameters. 

\par
\begin{figure}[h!]
    \centering
    \includegraphics[width=\linewidth]{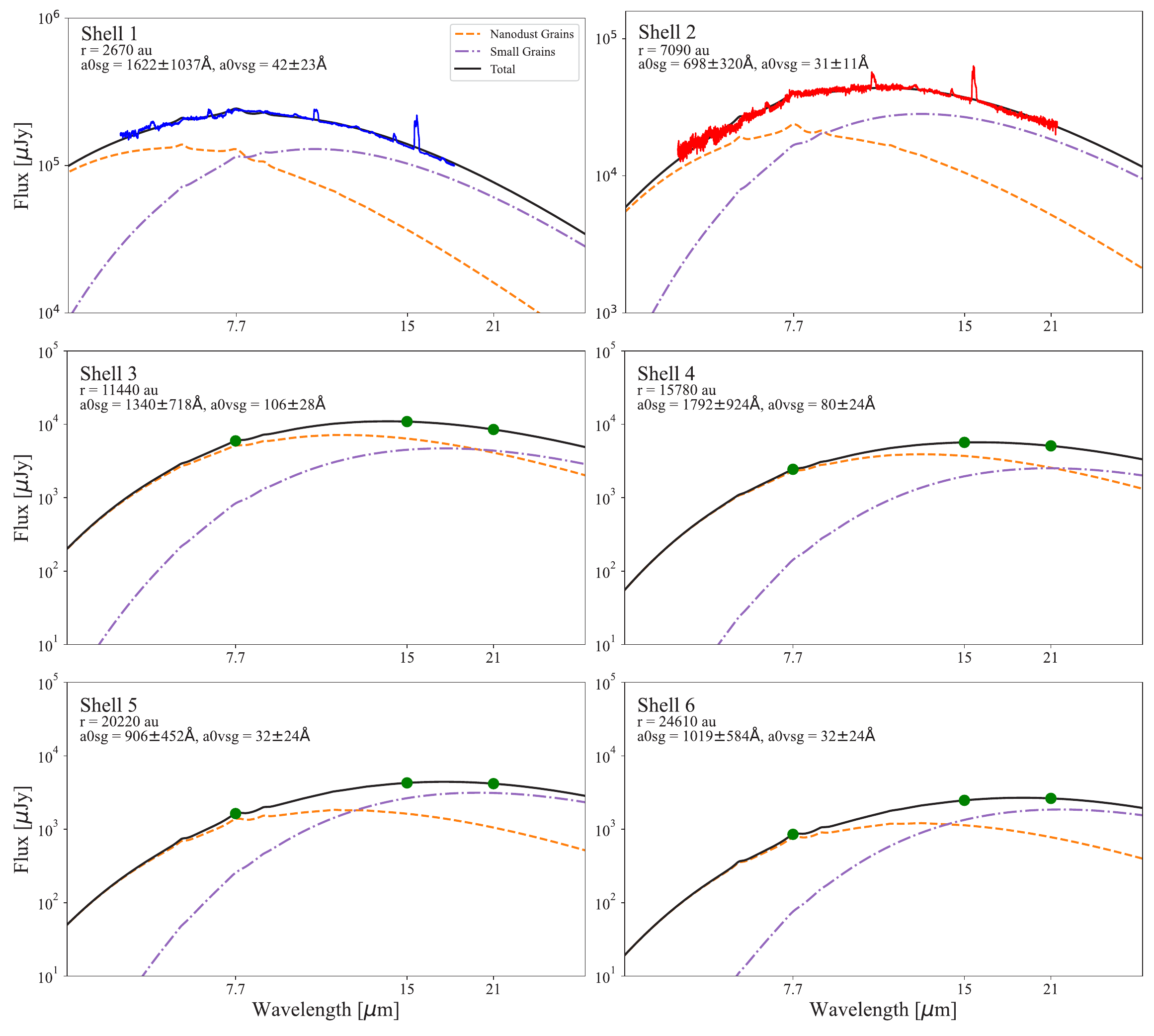}
    \caption{{SED Fitting with DustEM.} Best-fit nanodust grain (orange dashed line) and larger grain (purple dotted–dashed line) DustEM SED models fitted to the extinction-corrected MIRI+MRS flux densities of the circumstellar dust Shell 1 (\textit{top left, blue}) and Shell 2 (\textit{top right, red}) and the MIRI Imager 3-band SED dust Shells 3, 4, 5, and 6 in the C1 direction (\textit{green dots}). }\label{fig:DustEM_MRS}
\end{figure}

 Using the custom apertures described in Section \ref{obs}, we extracted spectra from the MIRI+MRS data for Shell 1 (2670 au) and Shell 2 (7090 au) in the C1 direction and constructed 3-band MIRI+Imager SEDs of 10 shells in the C1 and C0 directions and 7 shells in the E direction. We fitted these spectra and 3-band SEDs using DustEM. Figure~\ref{fig:DustEM_MRS} shows the resulting SED fits to the MIRI+MRS spectra at Shell 1 and Shell 2 in the C1 direction and to the MIRI+Imager 3-band SEDs from Shell 3 to Shell 6 in the C1 direction.
\par The centroids of the grain size distribution ($a_0$) we found by fitting the MIRI+MRS SED at Shell 1 are 42$\pm{23}$ \AA~for the very small grains and 1622$\pm1037$ \AA~for the small grains. At Shell 2 the centroids are 31$\pm11$ \AA~for the very small grains and 698$\pm320$ \AA~for the small grains.
\subsubsection{Dust Masses and Grain Size Abundances}
\label{dustmass}
\begin{figure}[t!]
    \centering
    \includegraphics[width=\linewidth]{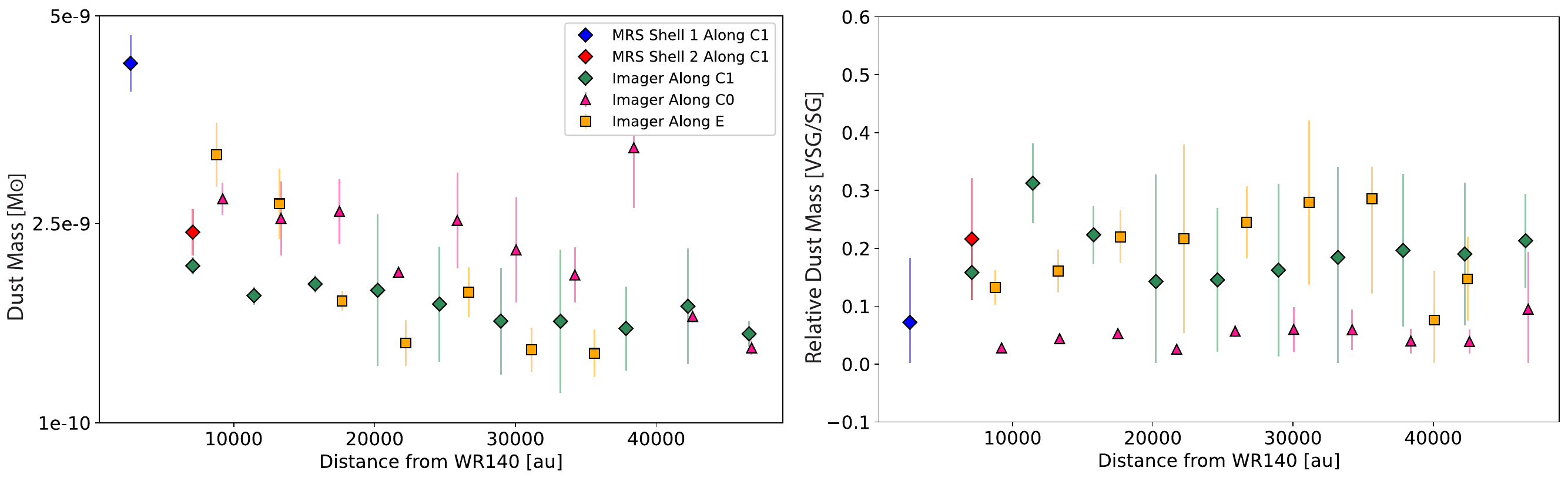}
    \caption{{Dust Masses and Mass Ratios over Distance.} Left: Dust mass obtained from the DustEM SED fits to the MIRI+MRS data of Shell 1 (\textit{blue diamond}) and Shell 2 (\textit{red diamond}) in the C1 direction and to the MIRI+Imager data of all the shells in the C0 (\textit{pink triangles}), C1 (\textit{green diamonds}), and E (\textit{yellow squares}) directions; see \S~\ref{dustmass}. Right: Ratio of the dust mass of the very small grains to that of the small grains in Shell 1  and Shell 2 in the C1 direction and in all the shells in the C0, C1, and E directions, with the same point styles as in the left panel.}
    \label{fig:massratios}
\end{figure}
DustEM allows us to estimate the dust masses for each grain size population. Figure~\ref{fig:massratios} (left) illustrates the ratio of the mass of very small grains per shell to the mass of larger grains per shell derived from DustEM for all three directions. We find that this dust mass ratio does not change significantly with distance from the central binary beyond Shell 1. From just the MRS fits, we also find that the mass ratio of very small grains to larger grains increases from Shell 1 to Shell 2. The average dust mass ratios are 0.19, 0.05, and 0.22 in the C1, C0, and E directions, respectively. Our dust masses are consistent with those derived from a similar analysis by \cite{Lau2023} who found a total dust mass of M$_{\mathrm{d,Tot}} = 1.3\times10^{-9}\mathrm{M}_{\odot}$ using ground-based data. 

We used the dust mass as a function of distance derived from our SED modeling to make inferences about the contribution of WR 140 to ISM dust enrichment. The dust mass per shell in the C1 direction is stable with distance (Fig.~\ref{fig:massratios}, right panel) after Shell 2 (7090 au). In the C1 direction, farther than Shell 1, the average dust mass is $1.52 \pm 0.22 \times 10^{-9}~M_{\odot}$; in the C0 direction the average dust mass is $2.23 \pm 1.73 \times 10^{-9}~M_{\odot}$; and in the E direction the average dust mass is $1.75 \pm 0.142 \times 10^{-9}~M_{\odot}$.

\section{Discussion}\label{discussion}
\subsection{Confirmation of Nanodust}\label{nanodust}
Previous ground-based studies of WR 140's circumstellar environment suggested the presence of nanodust grains in the inner two shells \citep{Lau2023}. However, these studies were limited by sensitivity and wavelength coverage in the infrared, leaving open questions regarding the abundance and processing of small grains in Shell 2 and beyond. The production and survival of nanodust is important for characterizing its impact on the ISM. The presence of small carbonaceous dust grains has been suggested in galaxies less than 1 billion years old, highlighting the gap in our understanding of stellar sources for nanodust grains across cosmic time \citep{Witstok2023}. By confirming the persistence of this nanodust around WR 140, we can gain insight into the contribution of WC stars to galactic dust budgets. 

Due to the small heat capacity and small absorption cross section of nanodust, each incident photon results in a high spike in temperature and a subsequent rapid loss of temperature, resulting in a stochastically heated grain population \citep{Draine2001}. {Small, nano-sized dust grains around WR~140 may be in the stochastically heated regime due to its intense UV radiation field where the absorption of a single photon can result in a significant jump in internal energy.}
Based on our dust color temperature map analysis (\S~\ref{variations}), our results are consistent with the emission from stochastically heated nanodust grains in the circumstellar material surrounding WR 140. 
The radial profiles of the dust color temperature maps (Fig.~\ref{fig:colortempprofiles_cycle1}) suggest that the dust around WR 140 contains populations of both relatively large grains and very small grains. Note that a constant radial profile of the dust color temperature would indicate that the emission is dominated by very small ($a\approx 0.001~\mu$m), stochastically heated grains \citep{Draine2001}, while a steeper radial profile with a power-law falloff of $r^{-0.38}$ \citep{Williams2009} would indicate that the emission is dominated by larger grains ($a\approx0.1~\mu$m) in thermal equilibrium with the radiation field. The power law indices of our profiles lie between these two limits at $\sim-0.15$. Our dust color temperature radial profiles verify the presence of dust grains small enough to undergo stochastic heating in all the shells that we can detect around WR 140 with JWST (Fig.~\ref{fig:colortempprofiles_cycle1} and Table 1). 

Notably, we find evidence of small grains in the inter-shell regions. Our analysis of the dust color temperature of the inter-shell regions shows that these regions are warmer than the shells (Fig.~\ref{fig:clumps_colortemps}). This inter-shell dust is most likely circumstellar because its radial temperature profile falloff is consistent with that of the shells, whereas foreground or background ISM temperatures should remain constant with radius. The presence of small grains inbetween the shells is substantiated by the detection of PAH/Aromatic Infrared Band (AIB) features in off-shell positions near the first two shells by \cite{Taniguchi2025}. One explanation for the inter-shell emission being dominated by smaller grains is that there is a line-of-sight projection effect in the binary system where the dust production rates are modified along the binary orbital phase, a well-known WR 140 feature. There may be a difference in grain size when the dust production turns on and off \citep{Han2022}, resulting in a trail of smaller grains behind the C1 features. This effect may also explain the appearance of warmer dust to the north of WR 140 (Fig.~\ref{fig:tempmaps_cycle2}). 

\subsection{Grain Processing and Survival}\label{survival}
From our SED modeling (\S~\ref{modeling}), we find that most of the dust processing occurs between Shell 1 ($r = 2670$ au, $\sim5.6$ yrs old) and Shell 2 ($r = 7090$ au, $\sim13.6$ yrs old), where we see an almost 50$\%$ decrease in dust mass. {The independent and consistent SED modeling of all shells in each direction separately, especially the higher spectral resolution MRS spectra for Shells 1 and 2 in the C1 direction, ensure a minimum uncertainty on the dust mass in each shells. Perhaps the most convincing evidence for the dust mass decrease from Shell 1 to Shell 2 is the trend between the two MRS data points (Fig. \ref{fig:massratios} red and blue diamonds). Given that the geometry is well characterized \citep{Han2022}, any potential uncertainties on the geometry are unlikely a dominant factor in the dust mass uncertainties. While it is worth noting that the dust grains size remains the largest uncertainty across the models, if we hold it fixed rather than fit it independently for each shell, the trend remains that the largest decrease in dust mass is between Shell 1 and Shell 2.} Furthermore, the mass ratio of very small grains to small grains increases from Shell 1 to Shell 2 in C1, but holds steady at 0.19 at larger radii (Fig.~\ref{fig:massratios}, right panel). The initial increase in abundance of nanodust grains, accompanied by the decreasing dust mass (which is dominated by the small grain mass), likely indicates that after the dust forms near the central binary, it undergoes an initial period of small grain disruption as it moves outward.

The likely mechanism for such disruption in the circumstellar region near WR 140 is radiative torque disruption (RATD; \citealt{Hoang2019}), which occurs when the UV radiation field of the stars breaks a portion of the larger grains apart into smaller ones via radiative torques. {This mechanism has been shown to accurately describe grain disruption in a wide range of astrophysical environments including the heliosphere \citep{Ng2025}, the ISM \citep{Draine1997}, and close to massive stars \citep{Hoang2019}. Specifically, \cite{Hoang2019} shows that RATD can exhibit varying affects depending on grain composition and size, so we are able to apply their RATD framework to the circumstellar dust formed by WR 140.}
\par
{In strong radiation fields (U $\gg$ 1) with mean wavelength $\bar{\lambda}$, like that of WR140, RATD can disrupt dust grains with sizes larger than a critical grain size $a_{disr}$ \citep{Hoang2019}.} In environments where $a_{\mathrm{disr}} \geq \bar{\lambda}/1.8$, following the derivation of $a_{\mathrm{disr}}$ from Equation (7) in \cite{Lau2023} (which utilized Equation (26) in \citealt{Hoang2019}), we can estimate $a_{\mathrm{disr}}$ as a function of distance $r_{\mathrm{dust}}$ from the stars.

\begin{figure}
    \centering
    \includegraphics[width=0.65\linewidth]{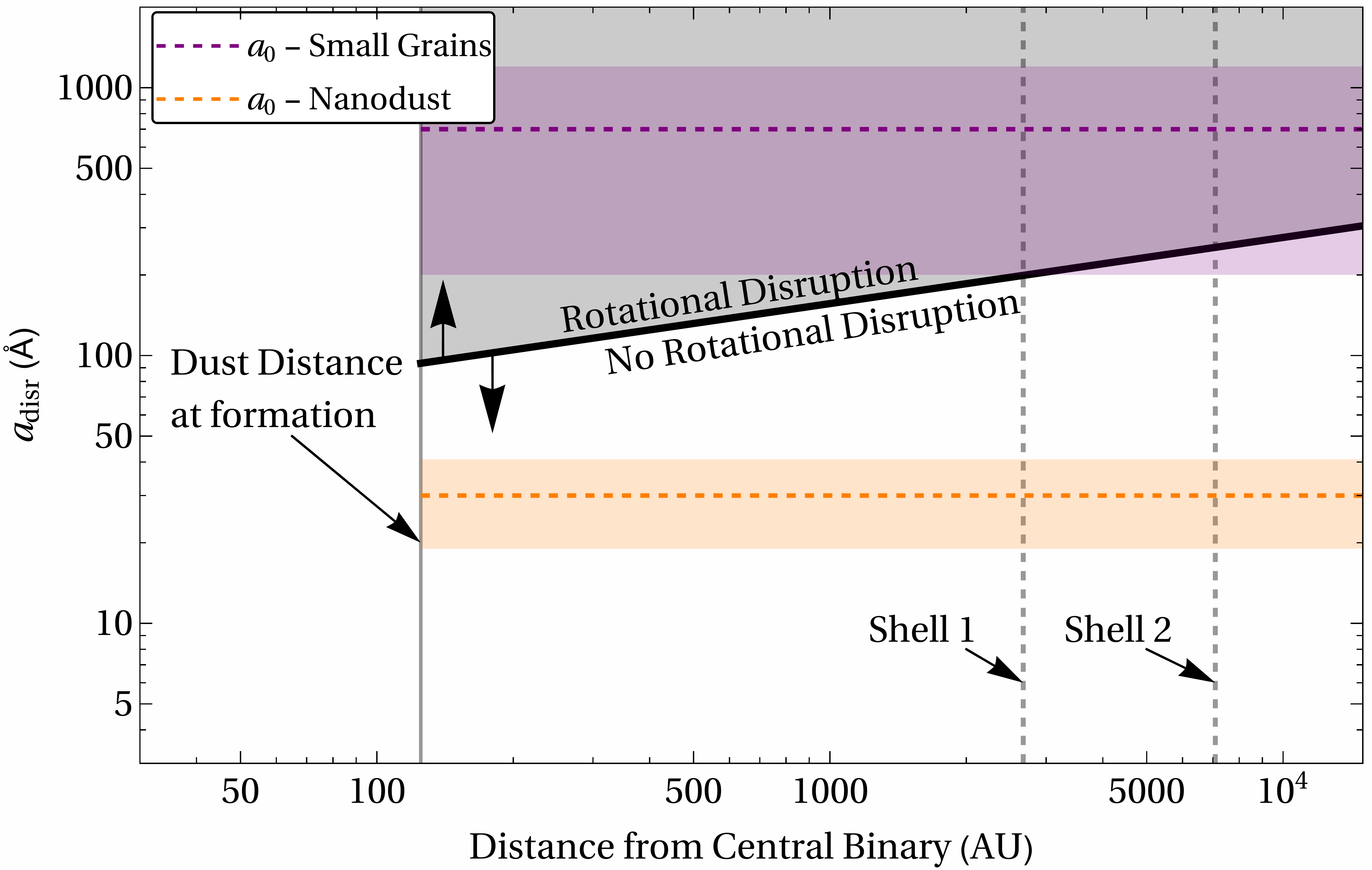}
    \caption{{RATD.} The critical size (a$_{disr}$) for radiative torque disruption of dust around WR 140 as a function of distance from the central binary based on the analytical RATD expressions from \cite{Lau2023} and \cite{Hoang2019}. Grains larger than a$_{disr}$ will be disrupted by the RATD mechanism. The grain size centroids $a_0$ of the nanodust and larger grain components fitted to the Shell 1 and Shell 1 dust features are overlaid as orange-dotted–dashed and purple-dashed lines, respectively. The shaded regions represent the uncertainties on these values. The separation distances from the central binary to Shell 1 and Shell 2 are also overlaid on the plot.}
    \label{fig:RATD}
\end{figure}

Figure \ref{fig:RATD} shows the critical grain size $a_{\mathrm{disr}}$ vs. $r_{\mathrm{dust}}$ from WR 140 based on this calculation {and highlights that the grains are no longer susceptible to RATD after the radius of Shell 2. {Analytical }modeling by \cite{Williams2009} shows that the grains are not expected to continue growing in the stellar wind beyond $\sim$125 au from the stars (see also \citealt{Han2022,Lau2023}) and therefore the dominant variable in the RATD mechanism is not the grain size but rather a combination of factors including the radiation field and grain tensile strength.} We adopted a very high tensile strength for our grains of $S_{\mathrm{max}} = 10^{11}$ erg cm$^{-3}$, which was chosen following a similar analysis by \citet{Lau2023} who used $S_{\mathrm{max}} = 10^9$ erg cm$^{-3}$ and showed that all the larger grains would be disrupted by this mechanism. Markedly, the $\sim30$ \AA~nanodust grains in WR 140 fall below $a_{\mathrm{disr}}$, which implies that RATD should not destroy the newly formed nanodust presumably created from disrupted larger grains at close radii. Within the uncertainties of the larger grain sizes ($a\approx700\pm500$ \AA), RATD should not disrupt all of the larger grains before they reach the radius of Shell 2; this is consistent with our finding that a significant fraction of the dust created by WR 140 survives beyond Shell 2 (Section \ref{dustmass}). Of the remaining very small grains left behind by the RATD mechanism, a few percent are likely photo-destroyed in the region within 10,000 au from the central binary which results in the overall decrease in dust mass from Shell 1 to Shell 2. 

It is worth noting that the equations we used in the RATD calculations assume a 100$\%$ RATD efficiency; however, recent simulations by \cite{Hoang2025} demonstrate that RATD efficiency is closer to $\sim40\%$. Thus the high tensile strength we adopted may not be required to safeguard the larger grains from disruption. Under intense radiation, only a fraction of the grain population can actually be spun up to high angular momentum states and undergo RATD. As a result, a high fraction of dust can survive even in environments where RATD is expected to be important \citep{Hoang2025}.

Therefore, we find that the dust grains around WR 140 likely complete all processing within the first 13 years after creation. In turn, we find very little evidence of dust processing further from the stars. The survival rate of the dust is on the order of $30\%$, meaning that of all the dust created by WR 140 in each periastron passage, $70\%$ is disrupted within 7090 au of the binary. We obtain this survival rate by dividing the average dust mass of all the shells beyond Shell 2 in C1 by the dust mass in Shell 1. 

The nanodust grains created by WR 140 survive its intense stellar environment and appear to remain intact beyond 7090 au from the central binary. The relative abundance of the grains is steady after an initial increase from grain processing by the stellar radiation from Shell 1 to Shell 2 in C1 (Figure \ref{fig:massratios}). Many current models for growth of carbonaceous grains in the ISM require a ``bottom-up" approach, whereby a grain of nanometer size acts as a seed, which then undergoes processing (such as hydrogenation and accretion) to grow into a larger grain \citep{Hirashita2012,Priestly2021}. Given the survival of WR 140's nanodust population, it is likely that WR 140 is enriching the ISM with these seeds.

\section{Conclusions}\label{conclusion}
In this work, we presented dust color temperature maps of the dust surrounding WR 140, which were calculated from the ratio of the modified Planck function at two wavelengths. From these temperature maps, we created radial profiles of the dust color temperature, which allowed us to characterize the dust color temperatures as a function of distance from the stars. From the dust color temperatures we calculated the optical depths of the circumstellar material. Lastly, we carried out SED fitting to the emission of all the shells, including Shell 1 and 2 in the C1 direction observed with MIRI+MRS, using the numerical code DustEM.

Our analysis implies that the dust produced by WR 140 contains an optically thin population of nano-sized grains that are stochastically heated in the stellar radiation field. We find that the bulk of the dust processing occurs between the distances of Shell 1 and Shell 2. Beyond Shell 2 in the C1 direction, we find that the dust mass is stable at a level of 30$\%$ of the mass in Shell 1. Our models reveal a fixed mass ratio ($\sim$0.2) of very small grains to small grains in Shell 2 and beyond. Additionally, we find the dust processing yields are consistent with radiative torque disruption by UV emission from the stars.

{Our analysis followed similar methods to \cite{Lau2023} who used ground-based observations of the inner most dust shell to WR140, taken in 2020 at an orbital phase of $\phi\approx$ 4.45. The authors presented a dust temperature of 490K, a factor of 3 warmer than what we calculated for the same shell. This temperature discrepancy is caused by the difference in orbital phase between our observations. Our data were taken later in 2022 and 2023 at orbital phases $\phi\approx$ 0.71 and $\phi\approx$ 0.85, respectively. \cite{Lieb2025} showed that the dust shells are moving at a proper motion of $\sim$300 mas yr$^{-1}$, meaning we imaged the inner dust shell after it had moved more than 600 mas further from the stars than when \cite{Lau2023} had, and is therefore cooler. Our study expanded on their analysis by identifying trends across the more than 15 shells visible in our JWST images where their ground-based observations could only resolve the innermost dust.}

While the ISM boundary of the cavity carved out by the combined WR 140 winds has not yet been observed, it is {possible} that the dust formed by these massive stars enriches the ISM with the seeds for further dust processing. {A question remains on how much dust is able to survive in a massive stellar system should a SN occur, but it is worth noting that not all WR stars will end their lives as SN; some WR stars will collapse directly into black holes \citep{Fryer1999,Sukhbold2016}.} Current models for explaining the amount of dust we see in galaxies, especially those at high-redshift, rely on in-situ growth of dust grains in the ISM from nanodust seeds \citep{Michalowski2010, Inoue2011, Asano2013}. {Given that the timescales for stellar injection of dust by AGB stars is over $10^9$ yr and the timescales for grain fragmentation from larger grains into smaller ones is on the order of $\sim$5 Myr \citep{Jones1996}, a mechanism for efficient grain growth is needed to explain the entire distribution of dust grain sizes in both the Milky Way ISM \citep{Weingartner2001,Hirashita2013} and in high-redshift environments \citep{Liu2019,Toyouchi2026}. Accretion and coagulation are the main drivers of grain growth in the ISM, with accretion acting as the more efficient mechanism when the initial grain is very small when the grain radius is on the order of a$\approx0.001 \mu$m \citep{Hirashita2012}. Since a system like WR 140 can presumably inject the ISM with such very small grains in less than $\sim$ a few Myr, WR 140 may act as a local representative of an important class of stellar sources of dust in the early universe.} By confirming the endurance of nanodust in WR 140's circumstellar environment, we further our understanding of the role WCd binaries play in the dust history of our Galaxy and are enabled to ask questions about WC systems as dust sources at higher redshifts. 

\section{Acknowledgments}
The authors would like to thank T. Hoang of Korea Astronomy and Space Science Institute for their valuable insights on the RATD mechanism. E.P.L. acknowledges support from a NASA FINESST fellowship, award \#80NSSC24K1547. J.L.H. was funded by the National Science Foundation via award AST-1816944. N.D.R. is grateful for support from the Cottrell Scholar Award \#CS-CSA-2023-143 sponsored by the Research Corporation for Science Advancement and for support from NASA under award number 80GSFC24M0006. K.T. is supported by JSPS KAKENHI grant Nos. 21H01142, 24K17096, and 24H00252. A.A.C.S. is supported by the German \textit{Deut\-sche For\-schungs\-ge\-mein\-schaft, DFG\/} in the form of an Emmy Noether Research Group -- Project-ID 445674056 (SA4064/1-1, PI Sander) and acknowledges financial support by the Federal Ministry for Research, Technology and Space (BMFTR) via the Deutsches Zentrum f\"ur Luft- und Raumfahrt (DLR) grant 50 OR 2509 (PI Sander). This project was co-funded by the European Union (Project 101183150 - OCEANS). E.P.L. and J.L.H. recognize that the University of Denver resides on the ancestral territories of the Arapaho, Cheyenne, and Ute nations and that its history is inextricably linked with the violent displacement of these indigenous peoples, who were the first to observe the sky from this land. Data is available under MAST \dataset[DOI: 10.17909/3mkq-ck18]{https://doi.org/10.17909/3mkq-ck18}.

\appendix
\section{Dust Color Temperatures for Cycle 1}\label{appendixA}
We repeated the analyses presented in Section \ref{dustcolor} on the Cycle 1 data and found the dust color temperatures to exhibit equivalent trends to the Cycle 2 results. Here we present the Cycle 1 versions of Figures \ref{fig:tempmaps_cycle2}, \ref{fig:colortempprofiles_cycle1}, and \ref{fig:C1fluxprof}.  
\begin{figure}[h!]
    \centering
    \includegraphics[width=0.9\linewidth]{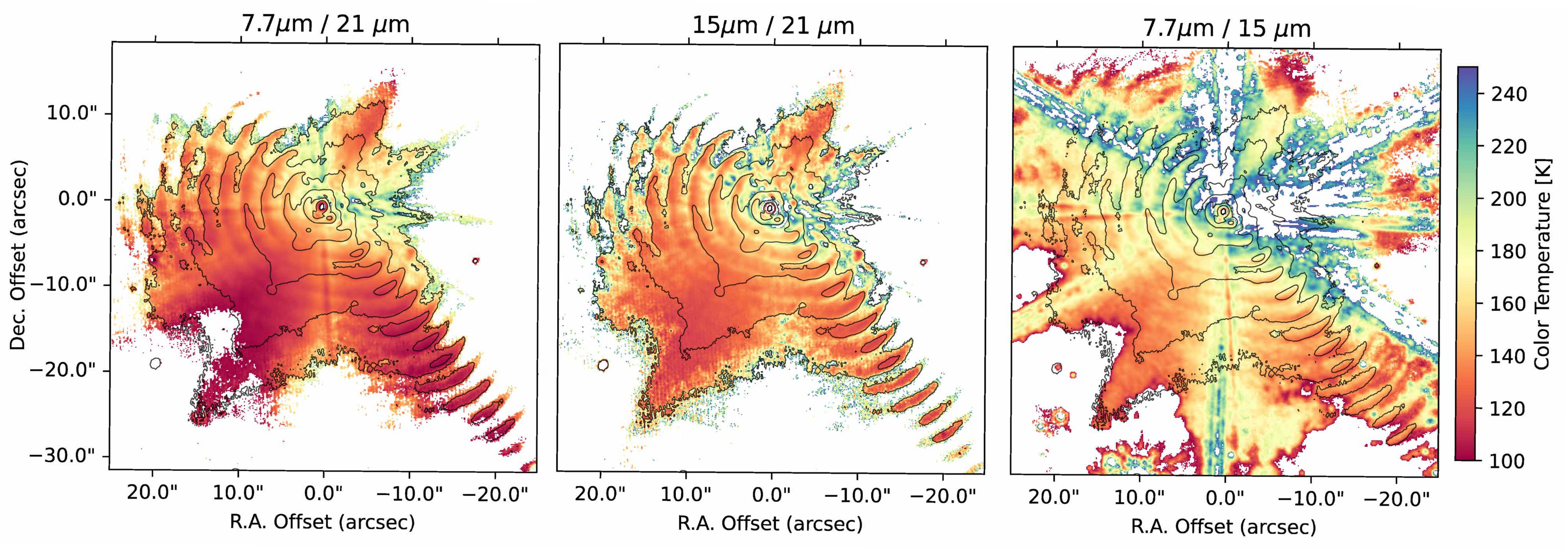}
    \caption{{Dust Color Temperature Maps (Cycle 1).} As in Figure \ref{fig:tempmaps_cycle2}, dust color temperatures of the dust in WR 140, calculated for each pixel element of the Cycle 1 MIRI images from the ratio of the modified Planck function at 7.7 $\mu$m/21 $\mu$m (left), 15 $\mu$m/21 $\mu$m (center), and 7.7 $\mu$m/15 $\mu$m (right).}
    \label{fig:cy1maps}
\end{figure}
\begin{figure}
    \centering
    \includegraphics[width=0.9\linewidth]{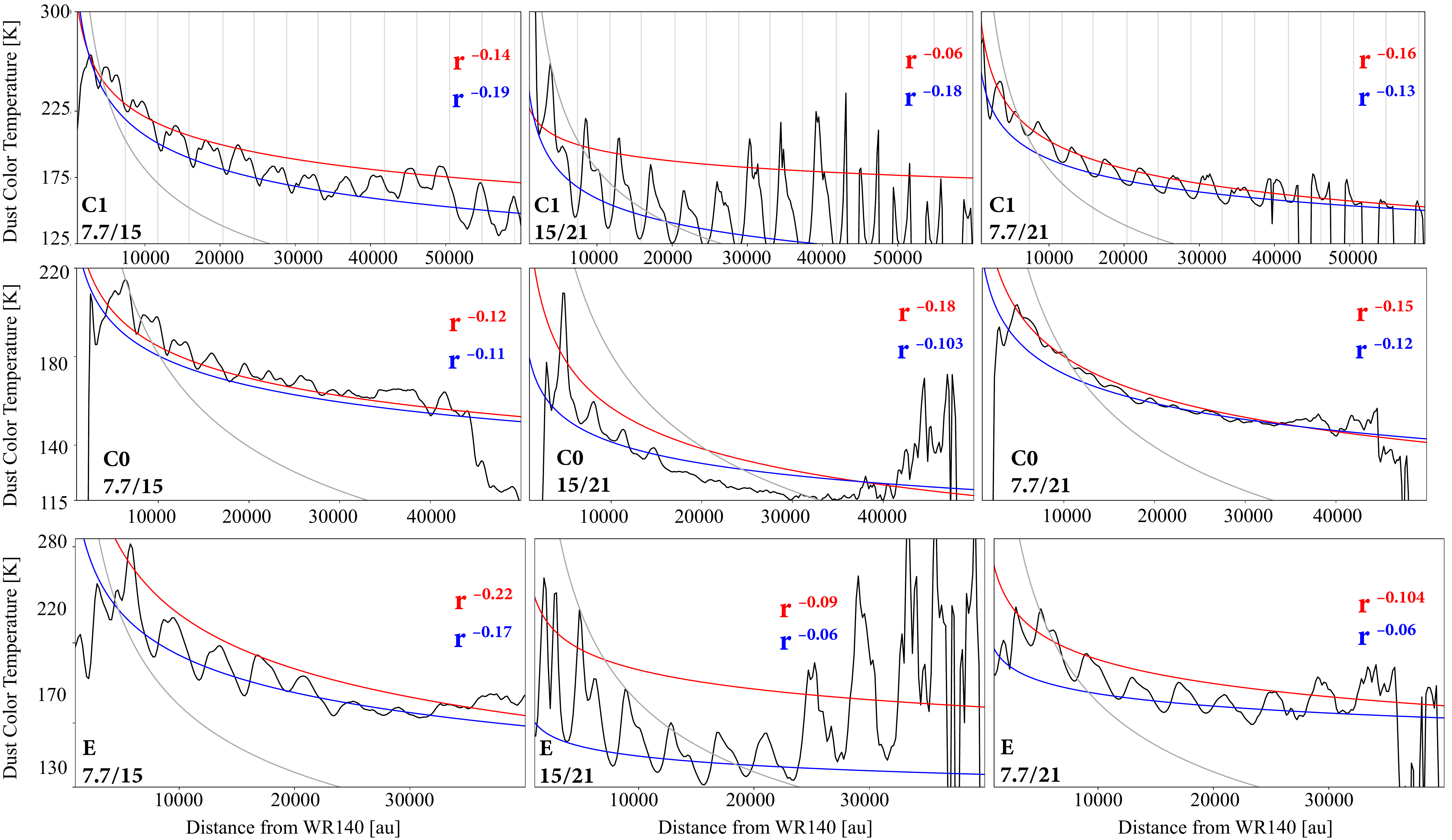}
    \caption{{Dust Color Temperature Profiles (Cycle 1).} As in Figure \ref{fig:colortempprofiles_cycle1}, median of 30 radial dust color temperature profiles (black lines) for Cycle 1 at 7.7~$\mu$m/15~$\mu$m (\textit{left}), 15~$\mu$m/21~$\mu$m (\textit{center}), and 7.7~$\mu$m/21~$\mu$m (\textit{right}) through the major dust structures defined in Figure \ref{fig:orientingfig}: C1 (top), C0 (\textit{middle}), and E (\textit{bottom}). Red and blue solid curves represent power-law fits to the temperature of the shells (minima) and inter-shells (maxima), respectively. The red and blue labels indicate the power-law index for the red and blue curves, respectively. Gray curves illustrate a power law index of $-0.38$, which is the expected falloff for dust in thermal equilibrium with the radiation field. Gray vertical lines in C1 (top) panels indicate the flux profile maxima which occur with a median separation of 2.67\arcsec~(4380 au at our assumed distance of 1.64 kpc; \citealt{Lau2022}).}
    \label{fig:cy1colortemps}
\end{figure}
\begin{figure}
    \centering
    \includegraphics[width=\linewidth]{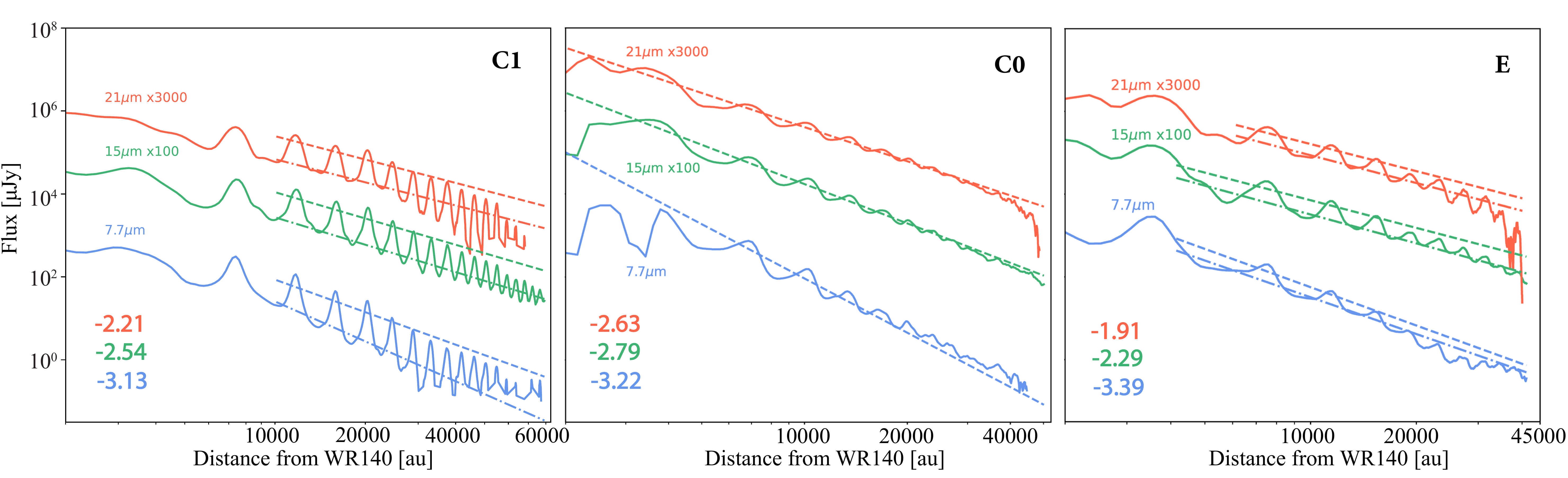}
    \caption{{Flux Profiles (Cycle 1).} As in Figure \ref{fig:C1fluxprof}, median of 30 radial flux profiles for Cycle 2 through C1 (left), C0 (middle), and E (right) at the three imaged wavelengths, 7.7 $\mu$m (blue), 15 $\mu$m (green), and 21 $\mu$m (red). The red, green, and blue labels indicate the power-law indices for the red, green, and blue fits, respectively. The 15 $\mu$m and 21 $\mu$m profiles have been multiplied by arbitrary scale factors of 100 and 3000, respectively, for clear visualization. Dashed and dash-dotted lines represent power-law fits to the shells (flux maxima) and inter-shells (flux minima), respectively.}
    \label{fig:cy1flux}
\end{figure}

\section{DustEM SED Fits Beyond Shell 6}\label{appendixB}
We present here the continued DustEM SED fits for shells 7 through 16  following those shown in Figure \ref{fig:DustEM_MRS}. The resulting dust masses calculated from these fits are presented in Section \ref{dustmass} (Figure \ref{fig:massratios}) and interpreted in Section \ref{discussion}.
\begin{figure}[hbtp]
    \centering
    \includegraphics[width=0.7\linewidth]{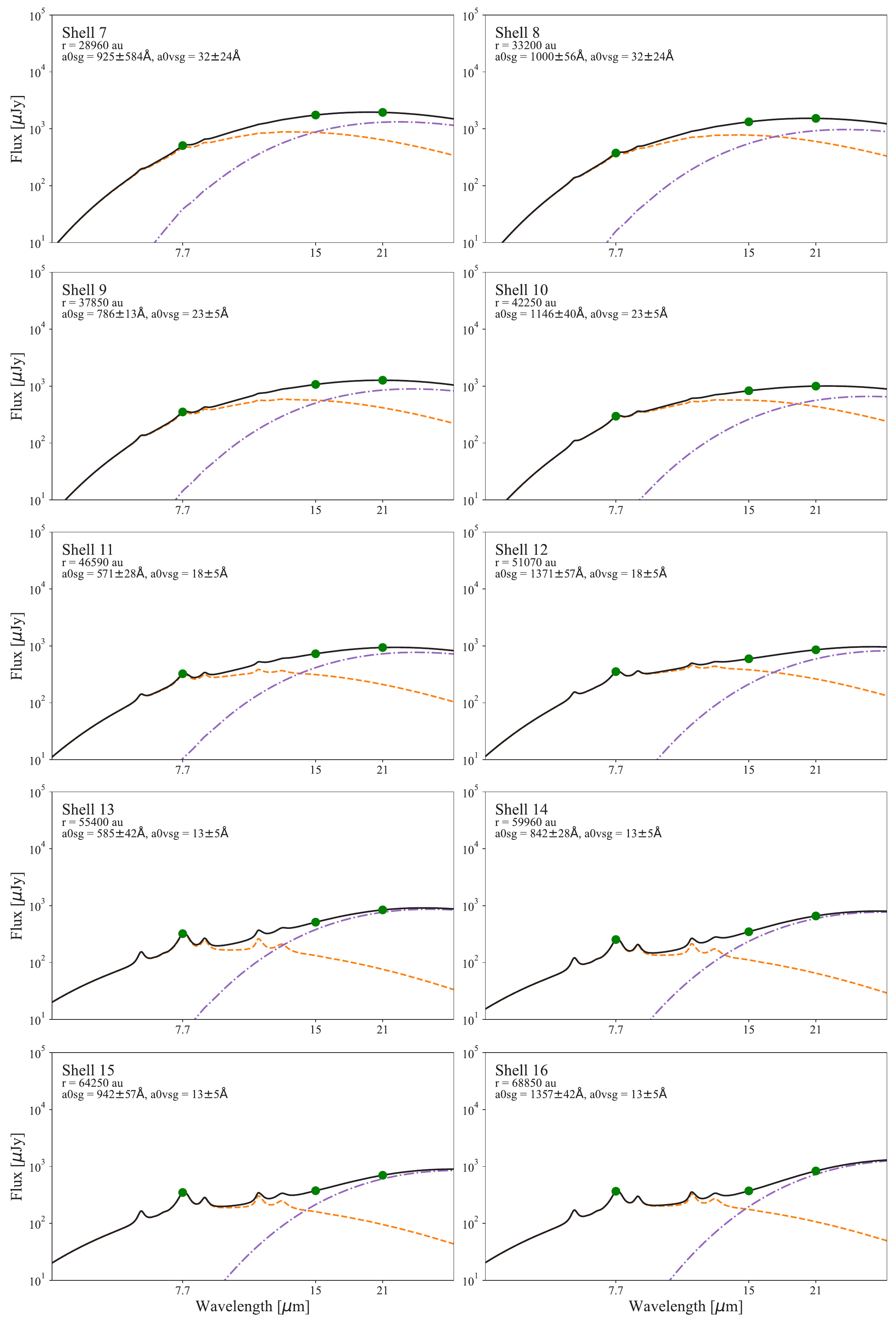}
    \caption{Continued from Figure \ref{fig:DustEM_MRS}. Best-fit nanodust grain (orange dashed line) and larger grain (purple dotted–dashed line) DustEM SED models fitted to the extinction-corrected MIRI+MRS flux densities of the MIRI Imager 3-band SED dust Shells 7 through 16 in the C1 direction (\textit{green dots}).}
    \label{fig:sedfitsbeyondshell6}
\end{figure}

\clearpage
\bibliography{new.ms.bib}{}
\bibliographystyle{aasjournal}

\end{document}